\documentclass[11pt]{article}
\pdfoutput=1
\usepackage[utf8]{inputenc}
\usepackage[T1]{fontenc}
\usepackage{lmodern}
\usepackage[a4paper,margin=1in]{geometry}
\usepackage{amsmath,amssymb}
\usepackage{graphicx}
\usepackage{booktabs}
\usepackage{longtable}
\usepackage{array}
\usepackage[font=small,labelfont=bf,skip=6pt]{caption}
\usepackage{microtype}
\usepackage{newunicodechar}
\usepackage[hidelinks]{hyperref}
\usepackage{xurl}

\newunicodechar{²}{\ensuremath{^{2}}}
\newunicodechar{−}{\ensuremath{-}}
\newunicodechar{ε}{\ensuremath{\varepsilon}}
\newunicodechar{τ}{\ensuremath{\tau}}
\newunicodechar{Δ}{\ensuremath{\Delta}}
\newunicodechar{π}{\ensuremath{\pi}}
\newunicodechar{≈}{\ensuremath{\approx}}
\newunicodechar{≤}{\ensuremath{\le}}
\newunicodechar{√}{\ensuremath{\surd}}
\newunicodechar{·}{\ensuremath{\cdot}}
\newunicodechar{₁}{\ensuremath{_{1}}}
\newunicodechar{₂}{\ensuremath{_{2}}}

\newenvironment{references}{\list{}{\leftmargin=1.5em\itemindent=-1.5em\itemsep=2pt\parsep=0pt}\small}{\endlist}

\title{Point-in-Time Financial Signals from Satellite, Drone and Wearable Imagery: The EARTH Framework}
\author{Saurabh Kohli\\[2pt] {\normalsize Independent Researcher}\\[2pt] {\normalsize\texttt{iSaurabhKohli@gmail.com}}}
\date{November 2026}

\begin{document}
\maketitle

\begin{abstract}
We test three premises behind using satellite, drone and wearable-camera imagery as financial signals, using published estimates and a calibrated simulation. First, coverage bias does not transfer across cities. Re-analysing reported correlations between Street View imagery age and block-group traits (n = 537, 425 and 622), the correlation with population density changes sign between Atlanta and Detroit (z = −7.38, p < 0.001; Cochran's Q = 66.8, I² = 97\%).

Second, look-ahead leakage is hard to detect. A power calculation, checked against a published t-statistic, shows that a leakage gap as large as the published daily out-of-sample R² of 0.0529\% would need about 46 years of data on one index, or about 1.4 years across 33 indices if they were independent. Re-analysing a published benchmark, standard language-model trading agents lose 18.9 percentage points more alpha out of sample than point-in-time models (Welch t = −9.69).

Third, the corrections work in simulation. Calibrated to the published coverage correlations, a doubly robust estimator removes a selection bias of 0.08 standard deviations whenever either its outcome model or its selection model is correct, and Laplace noise at a privacy budget of ε = 1 per wearer-day adds 6\% to estimation error (265\% at ε = 0.1).

From these results we derive EARTH, a release protocol of five steps: edge extraction on the device, anonymised aggregation, reweighting against a probability sample, a time lock that admits only models trained before the forecast date, and a hash-chained log. We document the data released to date by AI-glasses makers and imagery providers, and state four testable hypotheses, the first of which can be run on public Sentinel-2 imagery.

\medskip
\noindent\textbf{Keywords:} alternative data; remote sensing; look-ahead bias; vision-language models; nonprobability samples; differential privacy

\noindent\textbf{JEL classification:} G14, C53, C81, C83
\end{abstract}

\section{Introduction}

Remote sensing entered empirical finance as a measurement device. Counts of cars in retailer parking lots predict same-store sales growth. Investors who traded on those counts earned a factor-adjusted buy-minus-sell spread of 4.76\% (t = 3.93) over the three days around earnings announcements (Katona et al., 2025). Shadows inside floating-roof oil tanks let traders estimate crude inventories before the weekly government release, and prices reacted less to that release in weeks when satellites could see the tanks (Mukherjee et al., 2021). Both results come from commercial imagery interpreted by models trained for a single task.

Two developments change this setting. General-purpose vision and vision-language models now estimate socioeconomic quantities with little task-specific training (Zheng et al., 2026; Liu et al., 2025). The set of cameras has also widened beyond satellites and survey aircraft. Omdia counted 8.7 million AI glasses shipped in 2025, up 322\% on the previous year, and forecasts more than 15 million in 2026 (Omdia, 2026). Drones already measure commodity stockpiles and storm damage for the firms that own or insure those assets.

The finance literature has not asked what these changes do to the validity of vision-derived signals. Three problems stand out.

\begin{itemize}
\item \textbf{Temporal leakage.} A model pretrained on imagery from 2025 may already encode that a store closed or a port expanded. Any backtest that uses it for an earlier period is then contaminated.
\item \textbf{Selection.} Glasses and drones record where people choose to go, so their coverage depends on who owns the device and where they travel.
\item \textbf{Distribution and consent.} Signals sold to a few investors redistribute wealth. Frames recorded on public streets capture people who never agreed to be measured.
\end{itemize}

This paper makes three contributions. Section 3 assembles the evidence on vision-derived signals and reports each effect size with its source and review status. Section 4 uses published estimates to show that each problem is plausible and to bound how large it might be. Section 5 specifies a framework, EARTH, and Section 6 shows where and how each of its steps is applied and what data exist to apply them to. Section 7 tests the framework's premises on published data and checks two of its steps in a simulation calibrated to published estimates. Section 8 states four hypotheses for future data collection.

We collect no new primary data. The tests in Section 7 use estimates and sample sizes reported in the source studies, and the simulation is labelled as one. Statements about what EARTH would measure on new data are hypotheses. Section 9 sets out the weaknesses of the evidence and of this paper.

\section{Related literature}

\subsection{Imagery as private information in asset markets}

Katona et al. (2025) use the staggered start of satellite coverage across 44 US retailers from 2011 to 2017 to study unequal access to imagery. After coverage began, pre-announcement short selling predicted bad news more strongly and individual investors' buying predicted it less. Effective spreads and price impact around announcements rose by 19\% and 29\% of their sample means.

Mukherjee et al. (2021) identify the value of imagery from cloud cover: when clouds hide the storage hubs, official inventory announcements move prices more. Hao and Wang (2023) turn the same idea into a predictor. Cloudiness over eight US oil storage areas forecasts lower next-week WTI returns, with an in-sample t-statistic of −2.611 and an out-of-sample R² near 0.89\%. Yu et al. (2023) count containers in 83,672 Sentinel-2 images of 48 ports and forecast daily returns for 33 equity indices.

The common thread is timing. Imagery is valuable when it arrives before an official or corporate disclosure.

\subsection{Imagery in economic measurement}

Night lights have been used to improve GDP growth estimates in countries with weak statistics (Henderson et al., 2012). Jean et al. (2016) trained a convolutional network to predict night lights from daytime imagery. The learned features explained 37–55\% of the variation in cluster-level consumption across four African countries and 55–75\% of the variation in asset wealth across five.

Rolf et al. (2021) showed that random convolutional features with ridge regression perform close to a fine-tuned CNN. In the United States their R² runs from 0.45 for income to 0.91 for forest cover. At street level, Gebru et al. (2017) classified 22 million cars in 50 million Google Street View images from 200 US cities and estimated income, race, education and precinct voting.

Zheng et al. (2026) pretrain a vision transformer on about three million bi-temporal Landsat pairs. Their model predicts household asset wealth with R² of 0.73–0.87 in census-based tests and tracks decade-long change with R² of 0.46–0.69.

\subsection{General-purpose vision-language models}

CityLens (Liu et al., 2025) evaluates 17 vision-language models on 11 urban indicators in 17 cities, using one satellite image and ten street-view images per region. The best general model, scored through feature-based regression, reaches a mean R² of about 0.34, below a specialised model at about 0.42. Direct numerical prompting gives low or negative R². For GDP, R² is about 0.40 in Global North cities and 0.17 in Global South cities. Street-view images alone performed about as well as street view combined with satellite imagery.

\subsection{Look-ahead bias in pretrained models}

Benhenda (2026) runs large language models as trading agents over two periods. Standard models lose 15.3 to 21.8 percentage points of alpha between the in-sample and out-of-sample periods. Models trained only on data available at each date gain 0.3 to 1.3 points.

Chen et al. (2026) test time-series foundation models on equity returns in the United States and 13 other markets. Checkpoints trained past the forecast origin raised mean squared forecast error in 18 of 20 US model-horizon combinations; the median point-in-time advantage was 5.94\% of historical-average error. The direction of the bias is therefore an empirical question. Neither study covers vision models.

\subsection{Privacy of first-person video}

Li et al. (2025) show that foundation models infer the wearer's gender, race and age from egocentric video at roughly 70–80\% accuracy zero-shot. After fine-tuning, they re-identify the wearer across their own videos at an 81.2\% top-1 hit rate.

In February 2026 the Electronic Privacy Information Center asked the US Federal Trade Commission to investigate reported plans to add face recognition to Meta's glasses (ID Tech Wire, 2026). For crowdsourced imagery, the privacy question concerns the wearer as well as the bystander.

\section{Evidence base}

Table 1 lists the studies this paper relies on, with the estimate each reports as stated by its authors. Rows marked ``preprint'' have not completed peer review, and their estimates should be read as provisional. We include no study whose reported numbers we could not read in the original or in a summary published by the authors' institution.

{\footnotesize\setlength{\tabcolsep}{4pt}
\begin{longtable}{>{\raggedright\arraybackslash}p{0.140\linewidth}>{\raggedright\arraybackslash}p{0.223\linewidth}>{\raggedright\arraybackslash}p{0.140\linewidth}>{\raggedright\arraybackslash}p{0.251\linewidth}>{\raggedright\arraybackslash}p{0.102\linewidth}}
\caption{Reported estimates from studies of vision-derived and pretrained-model signals}\label{tab:1}\\
\toprule
\textbf{Study} & \textbf{Sensor and sample} & \textbf{Outcome} & \textbf{Reported estimate} & \textbf{Status} \\
\midrule
\endhead
\href{https://doi.org/10.1017/S0022109023001448}{Katona et al. (2025)} & Satellite car counts (RS Metrics), 44 US retailers, 67,078 stores, 2011Q1–2017Q4 & Factor-adjusted 3-day announcement returns & Buy-minus-sell spread 4.76\% (t = 3.93); 4.73\% after loan fees & Peer reviewed (JFQA) \\
\href{https://econpapers.repec.org/RePEc:eee:jfinec:v:141:y:2021:i:1:p:234-254}{Mukherjee et al. (2021)} & Satellite oil-tank imagery (Cushing, Patoka); factory imagery, 4 Chinese provinces & Price response to official releases & Smaller response when imagery is available (cloud-based identification) & Peer reviewed (JFE) \\
\href{https://doi.org/10.1057/s41599-023-02128-5}{Hao and Wang (2023)} & MODIS cloud cover over 8 US storage areas, 2014–2021 & Next-week WTI return & t = −2.611; out-of-sample R² ≈ 0.89\%; certainty-equivalent gain 262 bp a year at risk aversion 3 & Peer reviewed (HSSC) \\
\href{https://doi.org/10.1057/s41599-023-01891-9}{Yu et al. (2023)} & 83,672 Sentinel-2 images, 48 container ports, 2017–2021 & Daily returns, 33 indices in 28 countries & Mean out-of-sample R² 0.0529\%; timing strategy Sharpe ratio 1.19 & Peer reviewed (HSSC) \\
\href{https://doi.org/10.1126/science.aaf7894}{Jean et al. (2016)} & Daytime imagery via night-light transfer learning, 5 African countries & Cluster consumption; asset wealth & R² 0.37–0.55 (consumption); 0.55–0.75 (assets) & Peer reviewed (Science) \\
\href{https://doi.org/10.1038/s41467-021-24638-z}{Rolf et al. (2021)} & Random convolutional features, US and global imagery & 7 US outcomes & R² 0.45 (income) to 0.91 (forest cover) & Peer reviewed (Nat. Commun.) \\
\href{https://arxiv.org/abs/1702.06683v2}{Gebru et al. (2017)} & 50M Street View images, 200 US cities & Demographics; voting & 88\% / 82\% accuracy for the city-level voting rule & Peer reviewed (PNAS) \\
\href{https://arxiv.org/html/2604.23166v1}{Zheng et al. (2026)} & \textasciitilde{}3M bi-temporal Landsat pairs, 34 African countries & Asset wealth index, levels and change & R² 0.73–0.87 (levels); 0.46–0.69 (decadal change) & Preprint \\
\href{https://arxiv.org/html/2506.00530v2}{Liu et al. (2025)} & 17 vision-language models, 17 cities & 11 urban indicators & Best mean R² ≈ 0.34; GDP R² 0.40 (North) vs 0.17 (South) & Preprint \\
\href{https://arxiv.org/html/2601.13770v1}{Benhenda (2026)} & 3 standard and 3 point-in-time LLM trading agents & Alpha decay, in-sample to out-of-sample & −15.25 to −21.77 pp (standard); +0.31 to +1.30 pp (point-in-time) & Preprint \\
\href{https://arxiv.org/html/2609.20554}{Chen et al. (2026)} & 5 time-series foundation models, US and 13 markets & Forecast error by training vintage & Post-origin training raised MSFE in 18 of 20 US cases; median 5.94\% & Preprint \\
\href{https://arxiv.org/html/2409.15386v3}{Fan et al. (2025)} & 2.59M Street View locations, Greater London & Building and facade coverage & 62.4\% of buildings reached; 12.4\% mean facade coverage & Peer reviewed (CEUS) \\
\href{https://makeabilitylab.cs.washington.edu/media/publications/Wang\_StreetViewForWhomAnInitialExaminationOfGoogleStreetViewSUrbanCoverageAndSocioeconomicIndicatorsInTheUs\_GeoIndustry2025.pdf}{Wang et al. (2025)} & Street View imagery age, 4 US cities, 2023 ACS & Correlates of imagery age & Seattle: income r = 0.276, non-white share r = −0.282 & Workshop paper \\
\href{https://arxiv.org/pdf/2506.12258}{Li et al. (2025)} & Egocentric video benchmarks & Wearer re-identification & 81.2\% top-1 (ego-to-ego, fine-tuned) & Peer reviewed (ICML) \\
\bottomrule
\end{longtable}}

Two features of the table matter for what follows. Market-facing evidence comes entirely from satellites; we found no peer-reviewed study that links drone or wearable imagery to asset prices. And the out-of-sample predictive power of the satellite signals is small in R² terms (0.05\% daily, 0.89\% weekly) even where it is economically meaningful.

\section{Threats to validity}

\subsection{Temporal leakage}

A vision-derived signal is produced by a model trained on some archive of images and labels. If any part of that archive is dated after the forecast origin, the backtest conditions on information an investor did not have. For text models this has been measured directly (Figure 1).

\begin{figure}[tbp]
\centering
\includegraphics[width=\linewidth]{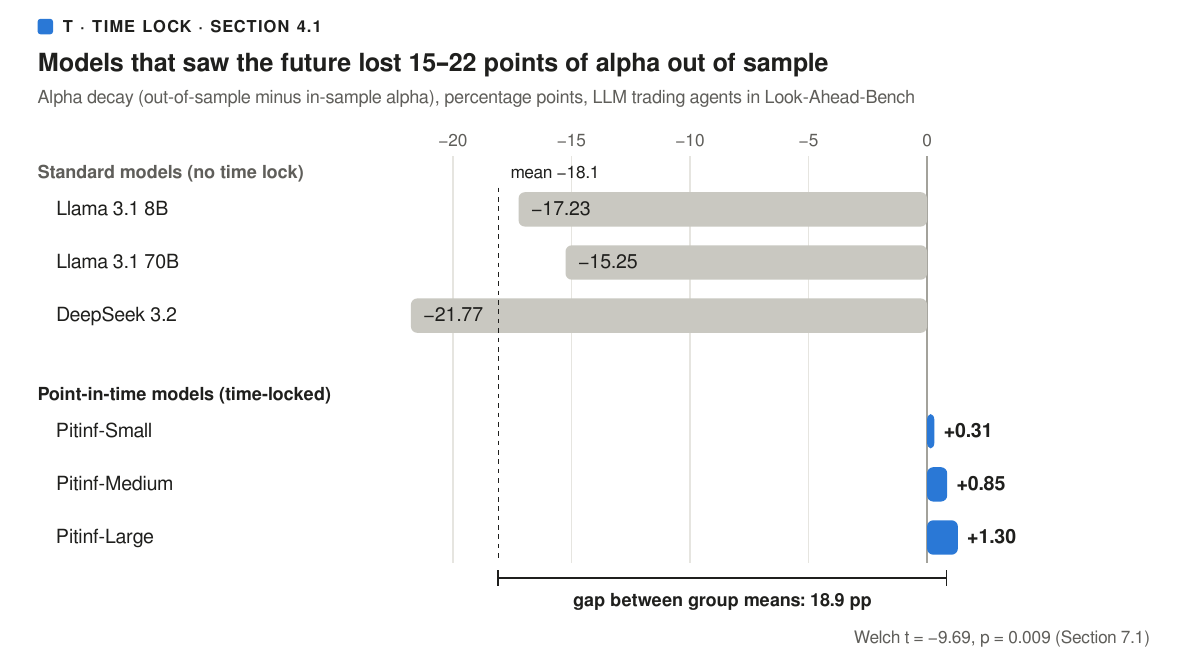}
\caption{Look-ahead bias in pretrained text models. Bars show alpha decay for three standard large language models and three models trained only on data available at each date, run as trading agents in the same framework. No equivalent measurement exists for vision models. \emph{Source:} Benhenda (2026), arXiv:2601.13770 · 6 LLM trading agents, two evaluation periods.}
\label{fig:1}
\end{figure}

Vision models are exposed through two routes. Pretraining archives are long: Zheng et al. (2026) pretrain on Landsat pairs from 2001 to 2022, so a 2015–2020 backtest using those weights would draw on later images of the same places. Fine-tuning labels can also leak, because a label such as ``store closed'' is recorded after the event it describes.

The sign of the resulting bias is not settled. Chen et al. (2026) find that time-series models trained past the forecast origin forecast worse, not better. We know of no estimate for vision models. Section 7.2 estimates how much data a test would need, and Section 8 states the test.

\subsection{Change is harder to see than level}

Prices respond to news, so a trading signal must track changes rather than levels. Figure 2 gives the cleanest published comparison we found: one model, one set of countries, scored on both.

\begin{figure}[tbp]
\centering
\includegraphics[width=\linewidth]{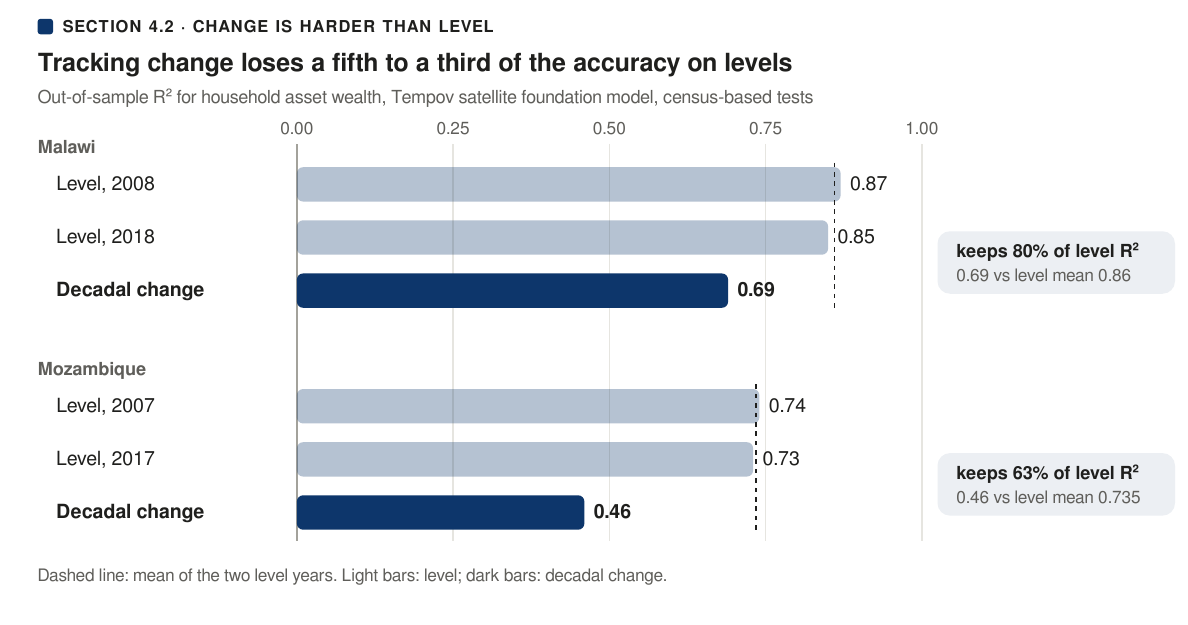}
\caption{Levels versus change. The same satellite foundation model predicts household asset wealth well in a given year but less well when the target is the change over a decade. Light bars are levels, dark bars decadal change; the dashed line marks the mean of the two level years. \emph{Source:} Zheng et al. (2026), arXiv:2604.23166 · Malawi and Mozambique census-based tests.}
\label{fig:2}
\end{figure}

R² falls by 0.16 to 0.18 in Malawi and by 0.27 to 0.28 in Mozambique when the target moves from level to decadal change. The authors report that baseline models often fall to near-random accuracy on change. Decadal change is far slower than the weekly or quarterly horizons at which markets price information, so accuracy at those horizons is unlikely to be higher.

\subsection{Coverage is not random}

Professional street-level imagery is already uneven. Google Street View reaches 62.4\% of buildings in Greater London, and residential buildings in outer areas are under-represented (Fan et al., 2025). Figure 3 shows that the age of Street View imagery in US cities moves with neighbourhood characteristics, and that the direction is not the same everywhere.

\begin{figure}[tbp]
\centering
\includegraphics[width=\linewidth]{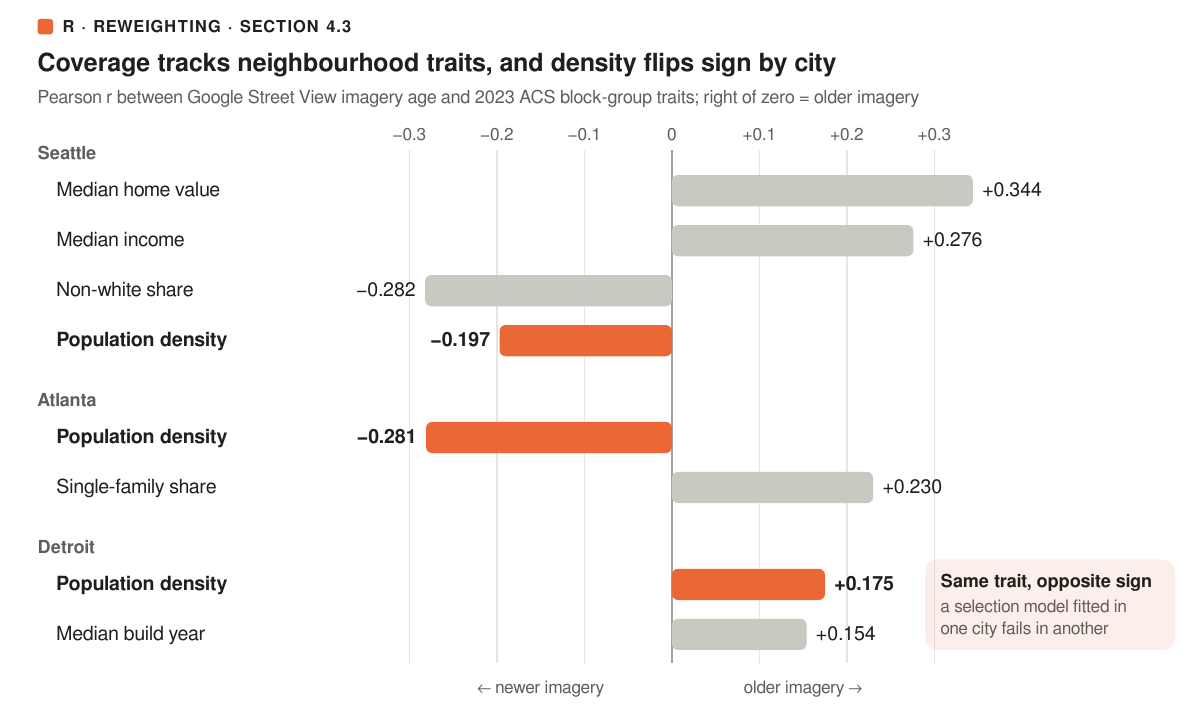}
\caption{Selection in professional street-level imagery. Bars show correlations between the age of Street View imagery and block-group traits. Population density, in orange (the colour of reweighting, R), is negative in Seattle and Atlanta and positive in Detroit. Chicago is omitted because the source does not report its coefficients in the text. \emph{Source:} Wang et al. (2025), GeoIndustry '25 · coefficients reported in the text for Seattle, Atlanta and Detroit.}
\label{fig:3}
\end{figure}

In Seattle, block groups with higher incomes and home values have older imagery. Density is negatively related to imagery age in Atlanta and positively related in Detroit. A selection model fitted in one city would therefore not transfer to another.

Consumer glasses would add the selection of their owners. Meta accounted for 85.2\% of 2025 shipments (Omdia, 2026), so coverage would also follow one vendor's sales geography. We found no published data on the demographics or daily routes of AI-glasses wearers. A calibration study would have to collect them.

\subsection{Who gains, and on what legal basis}

The distributional finding of Katona et al. (2025) is the clearest welfare result in this literature. Satellite coverage raised information asymmetry around announcements, and price discovery did not improve on average until roughly three years after coverage began.

The legal record points the same way. In September 2021 the US Securities and Exchange Commission fined App Annie \$10 million under Rule 10b-5 for selling app-usage estimates altered with non-aggregated company data, after telling data contributors their data would be aggregated and anonymised (Sidley Austin, 2021).

Drone collection beyond the operator's line of sight still needs case-by-case approval in the United States. The FAA proposed a general rule (Part 108) in August 2025, and the final text was still under White House review in September 2026 (UAV Coach, 2026). For glasses, the Electronic Frontier Foundation argues that bystanders cannot meaningfully consent to being recorded (ID Tech Wire, 2026).

These constraints shape design. A signal that depends on identifiable people cannot honestly be sold with the assurances App Annie gave.

\section{The EARTH framework}

EARTH is named for its five steps, in the order they run: Edge extraction on the device (E), Anonymised aggregation (A), Reweighting against a probability sample (R), a Time lock on model vintage (T) and a Hash-chained log (H). Sections 5.1 to 5.5 take them in that order, from top to bottom of Figure 4. The first four each answer a problem raised earlier: E and A the privacy and consent problems of Sections 2.5 and 4.4, R the coverage problem of Section 4.3, and T the temporal leakage of Section 4.1. The fifth records every release so that a referee or regulator can audit it.

\begin{figure}[tbp]
\centering
\includegraphics[width=\linewidth]{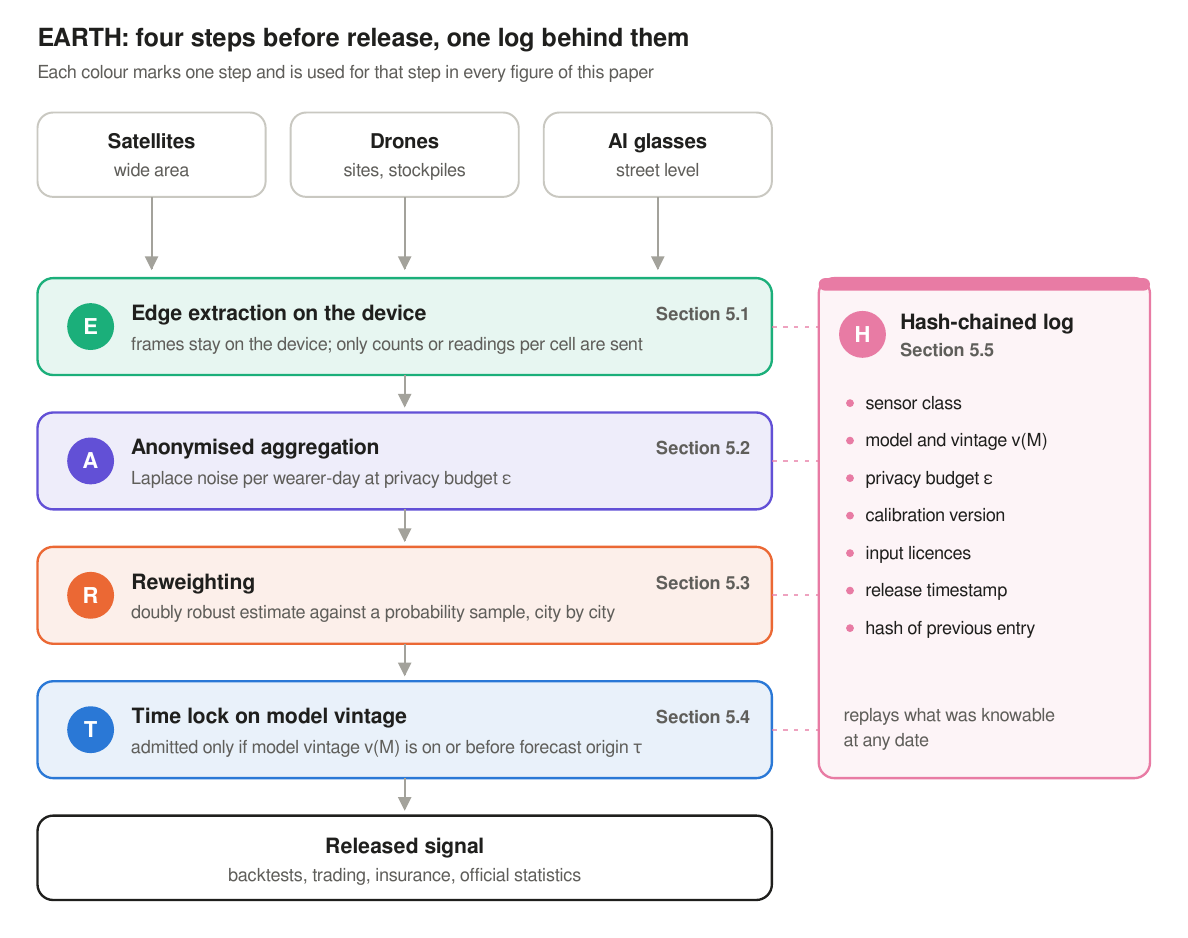}
\caption{The EARTH pipeline. Frames are reduced to counts on the device (E). Counts pass through anonymised aggregation (A), reweighting (R) and the time lock on model vintage (T) before release, and every step is written to the hash-chained log (H). \emph{Source:} Authors' design · section numbers refer to this paper.}
\label{fig:4}
\end{figure}

\subsection{Edge extraction (E)}

Raw frames do not leave the device. A model on the glasses, the drone or its ground station converts each frame into counts or readings per cell, for example store type by district by week, and only those values are transmitted. An aggregator, a data buyer or anyone who intercepts the stream therefore never holds the footage. The cell definition also fixes the unit that the next two steps protect and reweight. The on-device model is itself a model with a vintage, so the time lock (5.4) applies to it as well.

\subsection{Anonymised aggregation (A)}

The aggregator releases noisy totals using the Laplace mechanism (Dwork and Roth, 2014):

\begin{equation}
\tilde c = c + \mathrm{Lap}\!\left(\frac{\Delta}{\varepsilon}\right)
\end{equation}

Δ is the most one wearer can contribute to a cell, bounded by capping reports per wearer-day, and ε is the privacy budget. The protected unit is the wearer-day, because Li et al. (2025) show that wearers, and not only bystanders, can be re-identified from their own footage.

\subsection{Reweighting (R)}

Let $S_A$ be the nonprobability sample of vision observations (glasses or drone counts) and $S_B$ a probability sample with design weights $d_i^B$, such as an official survey or a store audit. Covariates x are observed in both. Let $\pi^A(x)$ be the probability that a unit enters $S_A$ and m(x) the outcome model. Following Chen, Li and Wu (2020), the doubly robust estimator of a population mean is:

\begin{equation}
\hat\mu_{DR} = \frac{1}{\hat N^{A}}\sum_{i\in S_A}\frac{y_i - m(x_i,\hat\beta)}{\pi^{A}(x_i,\hat\theta)} + \frac{1}{\hat N^{B}}\sum_{i\in S_B} d_i^{B}\, m(x_i,\hat\beta)
\end{equation}

It is consistent if either $\pi^A$ or m is correctly specified. The covariates should include the neighbourhood traits that Figure 3 shows can drive coverage, estimated separately by city.

\subsection{Time lock (T)}

For every model M, EARTH records its vintage v(M), the latest date of any image or label used in pretraining or fine-tuning. A signal may enter a forecast made at origin τ only if $v(M) \le \tau$. The leakage gap compares a model trained past the origin with one that was not:

\begin{equation}
L(\tau) = P\big(s^{(v_1)};\tau\big) - P\big(s^{(v_0)};\tau\big), \qquad v_0 \le \tau < v_1
\end{equation}

Here P is out-of-sample performance. For return prediction we use the out-of-sample R² of Campbell and Thompson (2008):

\begin{equation}
R^2_{OS} = 1 - \frac{\sum_{t}\left(r_{t+1}-\hat r_{t+1}\right)^2}{\sum_{t}\left(r_{t+1}-\bar r_{t+1}\right)^2}
\end{equation}

Equal predictive accuracy is tested with Clark and West (2007) for nested models and Diebold and Mariano (1995) otherwise. Few providers of vision models publish the date range of their imagery, so in practice EARTH requires controlled vintages: the same architecture pretrained on archives truncated at successive dates.

Figure 5 draws the rule on a time line.

\begin{figure}[tbp]
\centering
\includegraphics[width=\linewidth]{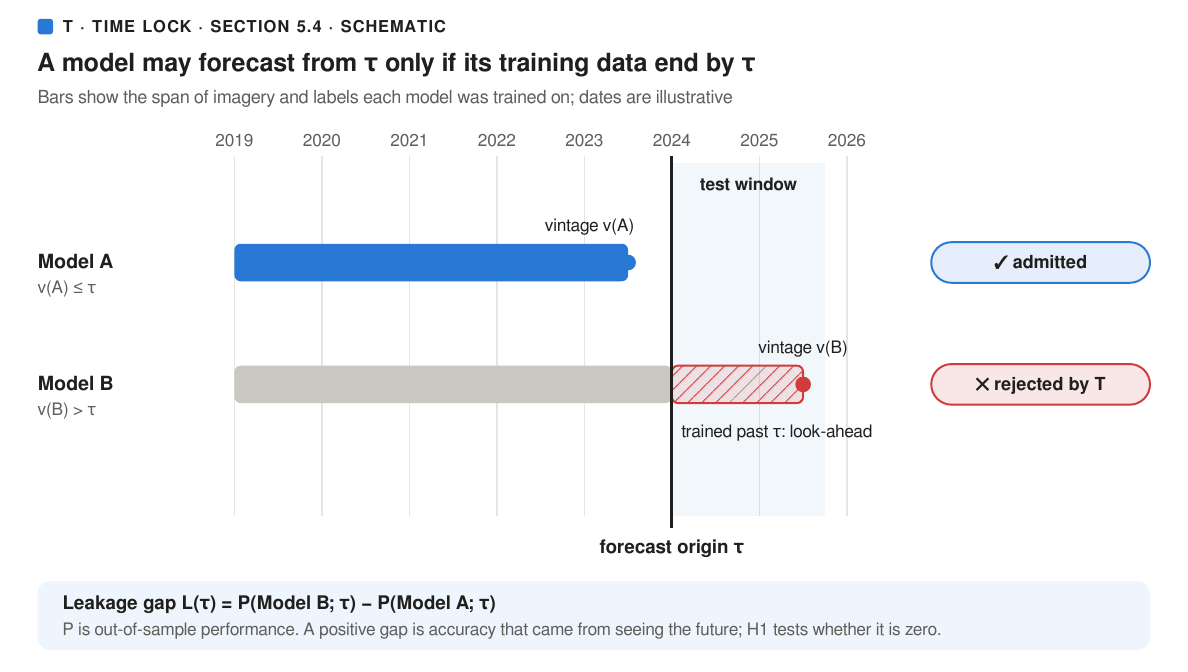}
\caption{The time lock. Model A was trained only on data up to its vintage v(A), which falls before the forecast origin τ, so it may be used. Model B was trained on data past τ and is rejected. The leakage gap compares the two over the same test window. \emph{Source:} Authors' design · dates illustrative.}
\label{fig:5}
\end{figure}

\subsection{Hash-chained log (H)}

Each released value is stored with its sensor class, model identifier and vintage, privacy budget, calibration version, the licence of every input and the release timestamp. Each entry also carries a cryptographic hash of the entry before it. Changing any past entry changes every later hash, so a backtest cannot be rebuilt silently on revised inputs. This is an append-only audit log of the kind used in certificate transparency (Laurie, Langley and Kasper, 2013); it does not require a blockchain. A backtest can then reproduce what was knowable at any date, and a data buyer can document due diligence of the kind the App Annie case showed was missing.

Figure 6 shows how the chain exposes a changed entry.

\begin{figure}[tbp]
\centering
\includegraphics[width=\linewidth]{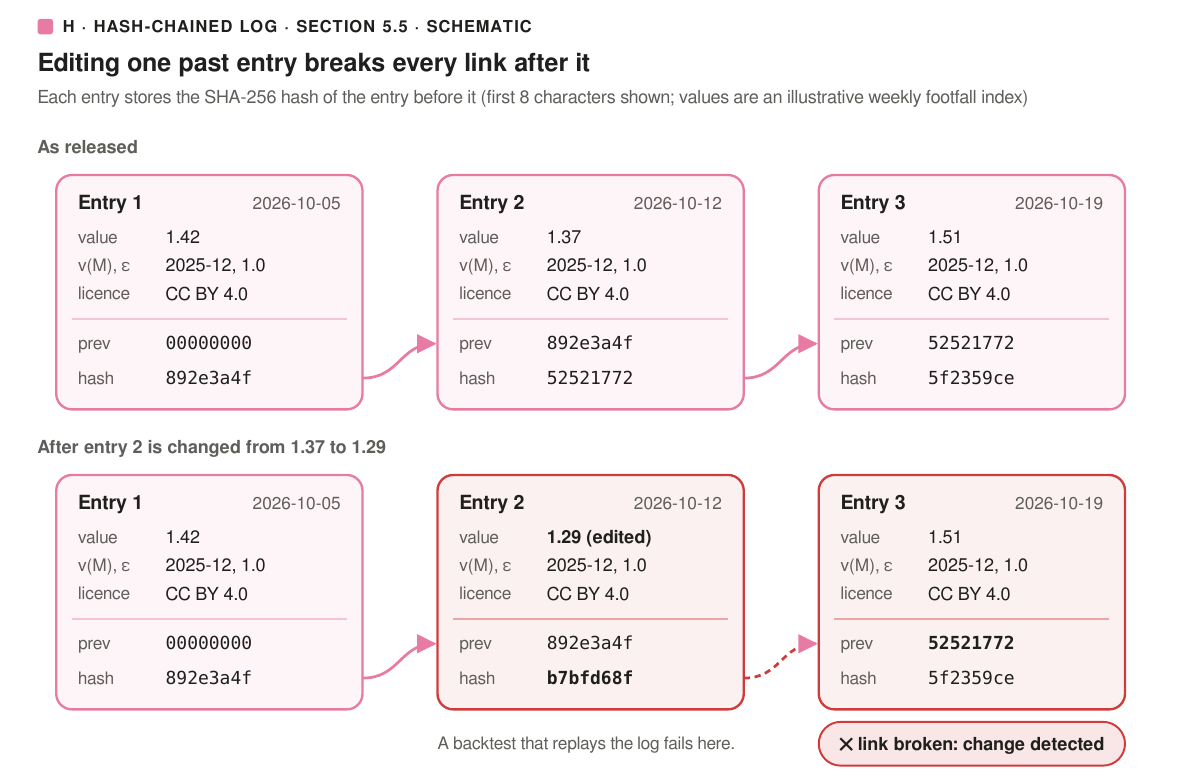}
\caption{The hash-chained log. In the top row each entry carries the hash of the one before it. In the bottom row entry 2 has been changed after release, so its hash changes and no longer matches the value stored in entry 3. \emph{Source:} Authors' design · values illustrative; hashes are SHA-256 digests of the entries shown.}
\label{fig:6}
\end{figure}

\section{Where and how EARTH is applied}

EARTH is meant for anyone who turns imagery into a number that money depends on. Table 2 lists five such users and the steps each needs most. A backtest depends chiefly on the time lock (T). A price index built from AI glasses depends chiefly on anonymised aggregation (A) and reweighting (R).

{\footnotesize\setlength{\tabcolsep}{4pt}
\begin{longtable}{>{\raggedright\arraybackslash}p{0.167\linewidth}>{\raggedright\arraybackslash}p{0.140\linewidth}>{\raggedright\arraybackslash}p{0.074\linewidth}>{\raggedright\arraybackslash}p{0.279\linewidth}>{\raggedright\arraybackslash}p{0.195\linewidth}}
\caption{Where EARTH's steps apply}\label{tab:2}\\
\toprule
\textbf{Use} & \textbf{User} & \textbf{Steps applied} & \textbf{Failure prevented} & \textbf{Evidence in this paper} \\
\midrule
\endhead
Backtesting a satellite or drone signal & Quantitative fund; academic researcher & T, H & Returns earned in backtest only because the model was trained after the forecast date & Figures 1, 5 and 10; Section 7.2 \\
Nowcasting prices or footfall from AI-glasses fleets & Statistical agency; central bank; fund & E, A, R & Re-identification of wearers; estimates tilted toward places owners visit & Section 2.5; Figures 3, 7, 9, 11, 12; Table 3 \\
Settling drone-assessed insurance claims or parametric triggers & Insurer; reinsurer & E, T, H & Disputes over what was knowable when a trigger fired & Section 4.4 \\
Buying a vision dataset & Compliance team of an investment manager & A, H & Sourcing misrepresentation of the kind in the App Annie case; use of imagery outside its licence & Section 4.4; Table 3 \\
Replicating a published signal & Journal editor; referee & T, H & Results that depend on an undisclosed model vintage & Sections 2.4 and 7.2 \\
\bottomrule
\end{longtable}}

In operation, the controls run in a fixed order:

\begin{enumerate}
\item \textbf{Register.} Record each model's vintage v(M) and each sensor's class before any data are collected (T, H).
\item \textbf{Define release cells.} Fix the unit of release, such as district by store type by week, and cap each wearer's or drone operator's contribution per cell. The cap sets Δ (A).
\item \textbf{Extract on the device.} Convert frames to counts or readings on the device and transmit only cell-level values with Laplace noise at the agreed ε (E, A).
\item \textbf{Reweight city by city.} Fit the selection model against a probability sample in each city and compute the doubly robust estimate. A selection model fitted in one city is not reused in another; Section 7.1 shows why (R).
\item \textbf{Apply the time lock.} Before a backtest or decision at origin τ, discard any signal produced by a model with $v(M) > \tau$ (T).
\item \textbf{Log the release.} Store sensor class, model and vintage, ε, calibration version, input licences and timestamp with each released value, chained to the previous entry by its hash (H).
\end{enumerate}

\textbf{Data available today.} Table 3 lists what glasses makers, analysts and imagery operators have released, each checked against the issuer's own release or, where marked, a named secondary report. No glasses maker publishes footage or usage data from consumer devices. What they publish are sales and shipment counts. These show where a wearable signal could exist, not what it would measure.

{\footnotesize\setlength{\tabcolsep}{4pt}
\begin{longtable}{>{\raggedright\arraybackslash}p{0.251\linewidth}>{\raggedright\arraybackslash}p{0.205\linewidth}>{\raggedright\arraybackslash}p{0.353\linewidth}>{\raggedright\arraybackslash}p{0.056\linewidth}}
\caption{Released data relevant to EARTH, as of 1 November 2026}\label{tab:3}\\
\toprule
\textbf{Source} & \textbf{Release} & \textbf{Figure} & \textbf{Step} \\
\midrule
\endhead
EssilorLuxottica (2026a), FY2025 results, 11 Feb 2026 & AI glasses sold in 2025 & More than 7 million units, all regions contributing & R \\
EssilorLuxottica (2026b), Q3 2026 revenue, 20 Oct 2026 & Wearables revenue (AI glasses and Nuance Audio) & Up 20\% year on year & R \\
Meta Platforms (2026), Q3 2026 earnings call & Reality Labs revenue & \$443 million, down 6\%; ``continued strong growth in AI glasses revenue''; no unit figures & R \\
Omdia (2026), 5 Mar 2026 & AI-glasses shipments, 2025 & 8.7 million (+322\%); Meta 85.2\%; mainland China 10.9\%, second to the US; 730,000 with a display, 84,000 of them Meta Ray-Ban Display & R \\
Counterpoint Research (2026a), 26 Feb 2026 & Smart-glasses shipments by region, H2 2025 & North America 37\%, Western Europe 30\%, China 6\%, India 2\% & R \\
Counterpoint Research (2026b), 21 Sep 2026 & AI-glasses shipments, H1 2026 & Up 263\% year on year; 96\% without a display & R \\
Kong et al. (2025), Aria Gen 2 Pilot Dataset & First-person multi-sensor recordings from Meta research glasses & 12 sequences of about five minutes; four participants & E, A \\
Umbra Open Data Program & Radar (SAR) imagery & Better than 25 cm; over 1,000 locations, about 20 revisited; modified CC BY 4.0 that permits resale and derived products & T \\
Wyvern Open Data Program & Hyperspectral imagery & 5.3 m, 23 bands, CC BY 4.0 & T \\
Vantor (formerly Maxar) Open Data Program & Imagery before and after disasters & CC BY-NC 4.0, which bars commercial use & H \\
SatVu (Satellite Evolution, 2025; IT Brief, 2026) & Thermal image of a bitcoin miner's data centre, Rockdale, Texas & 3.5 m; shows which cooling and electrical plant was under load; HotSat-2 in service since June 2026 & T \\
SpaceX S-1, 20 May 2026 (reported by Fortune, 2026) & Starlink operating data & 10.3 million subscribers in 164 countries and territories at 31 Mar 2026; no imagery & – \\
Hivemapper (reported by Blockworks, 2025) & Dashcam street imagery, contributors paid in a token & 644 million km driven, 21 million unique km; buyers include Lyft and Volkswagen's autonomous-vehicle unit & E, R \\
\bottomrule
\end{longtable}}

Three points in Table 3 bear on the design.

The first is coverage. In the second half of 2025, 67\% of smart-glasses shipments went to North America and Western Europe and 6\% to China (Counterpoint Research, 2026a). Omdia (2026) puts mainland China at 10.9\% for the whole of 2025. The two firms define the product differently, so the shares are not directly comparable. On either count, a glasses-derived index would cover wealthy Western cities first. That is a second layer of selection on top of the one in Section 4.3: who buys glasses, and then where they go. Reweighting (R) has to handle both.

\begin{figure}[tbp]
\centering
\includegraphics[width=\linewidth]{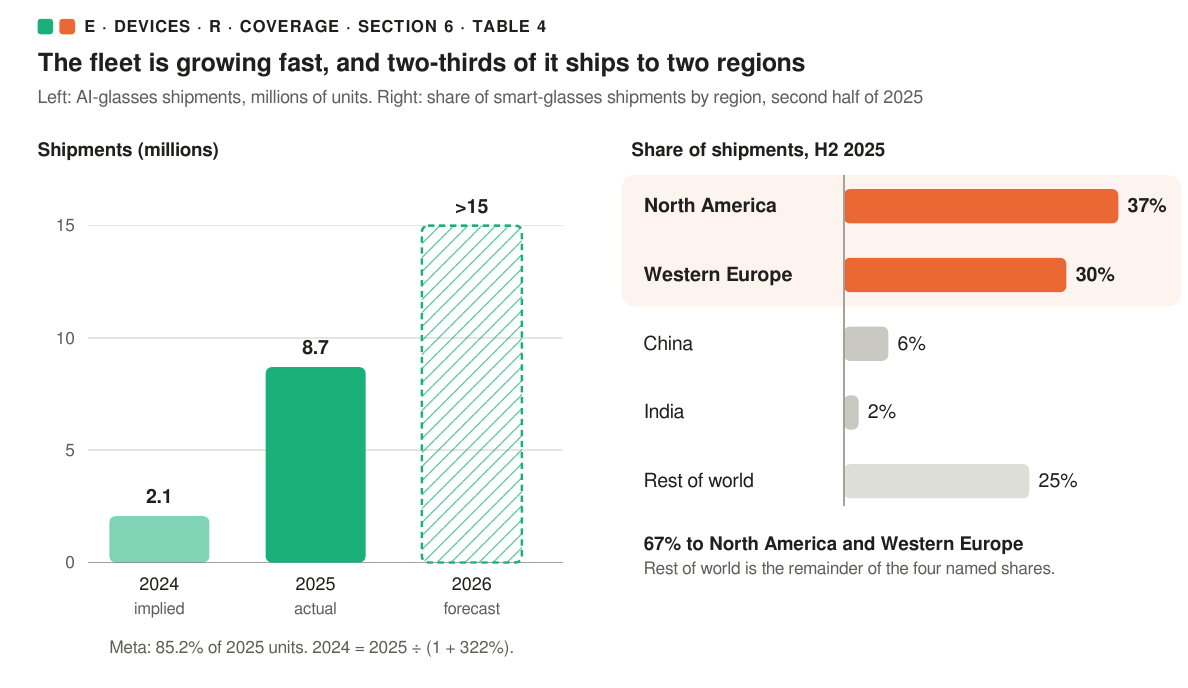}
\caption{The glasses fleet and where it goes. Left: AI-glasses shipments, with 2024 implied by Omdia's 2025 total and growth rate and 2026 Omdia's forecast. Right: regional shares of smart-glasses shipments in the second half of 2025. Counterpoint's category includes basic audio glasses, so the two panels do not share a denominator. \emph{Source:} Omdia (2026); Counterpoint Research (2026a) · 2024 implied from Omdia's 2025 total and growth rate.}
\label{fig:7}
\end{figure}

The second is access. The only first-person data Meta has released is a research pilot of 12 sequences of about five minutes each (Kong et al., 2025). H2 to H4 cannot be tested without a purpose-built fleet.

The third is licence. Umbra's open radar imagery may be resold and used to build commercial analytics. Vantor's open imagery is for non-commercial use and cannot lawfully feed a trading signal. The log (H) therefore records the licence of each input alongside its date.

\begin{figure}[tbp]
\centering
\includegraphics[width=\linewidth]{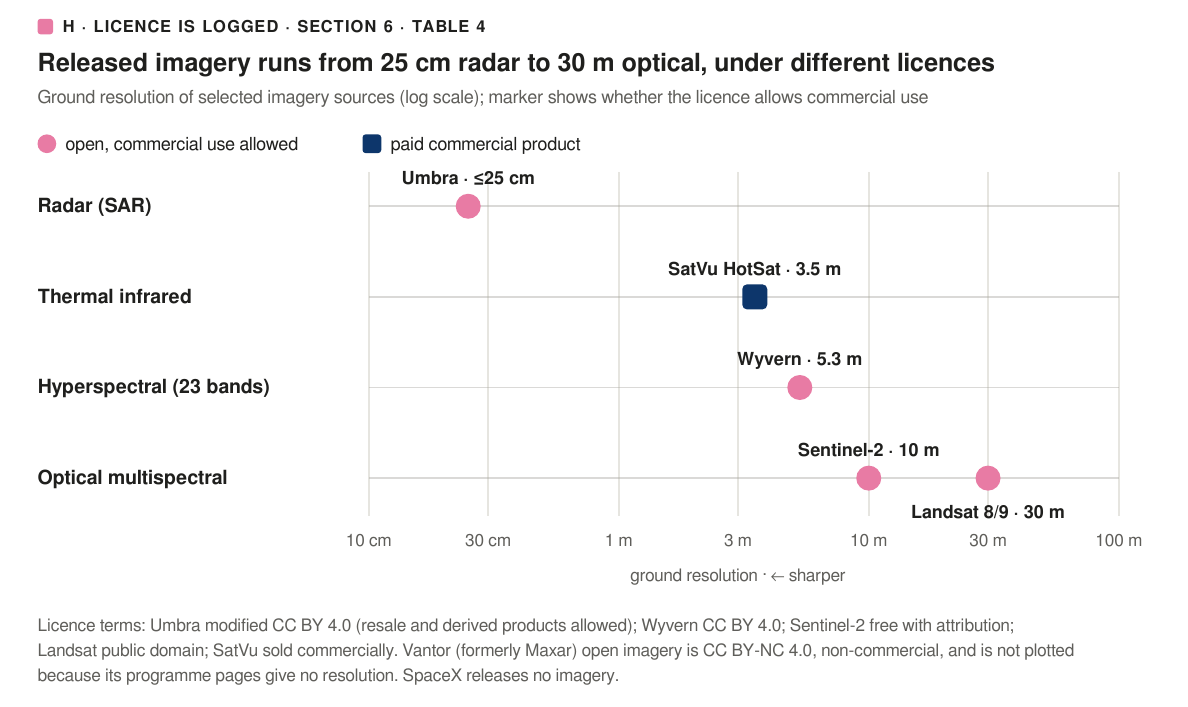}
\caption{Ground resolution and licence of five imagery sources named in Section 6. Circles are open data whose licence allows commercial use; the square is a paid product. Vantor's open imagery is omitted because its programme does not state a resolution. \emph{Source:} Umbra and Wyvern open-data catalogues; Satellite Evolution (2025); ESA (n.d.); USGS (n.d.).}
\label{fig:8}
\end{figure}

SpaceX publishes no Earth imagery. Reuters reported in 2024 that it is building an imaging constellation of hundreds of satellites for the US National Reconnaissance Office under a \$1.8 billion contract signed in 2021 (Roulette and Taylor, 2024). The output is classified. In commercial imagery SpaceX acts as a launcher; SatVu's third thermal satellite, for example, flew on a SpaceX rideshare (IT Brief, 2026).

\textbf{Digital assets.} Two of the sources in Table 3 connect imagery to digital-asset markets. Neither has been tested as a predictor. SatVu's thermal image shows which parts of a bitcoin miner's site were drawing power. Repeated over time, such images would bear on the miner's hashrate and, for a listed miner, on its shares; with HotSat-2 in service a time series is now possible. Hivemapper pays contributors in a token for street imagery and sells the resulting map data, so part of the demand for the token comes from buyers of imagery. We found no peer-reviewed study that links imagery to digital-asset prices. Any such link is a question EARTH would let researchers test, not a finding of this paper.

\section{Empirical analysis}

This section uses two kinds of evidence. Sections 7.1 and 7.2 apply standard tests to estimates and sample sizes printed in the source studies. Section 7.3 is a Monte Carlo simulation whose parameters are set to match published correlations. Its results show how EARTH's steps behave under those conditions; they are not estimates from new data. The code and full output are supplied as a supplementary file.

\subsection{Tests on published estimates}

\textbf{Selection does not transfer across cities.} Wang et al. (2025) report correlations between Street View imagery age and block-group traits for 537 block groups in Seattle, 425 in Atlanta and 622 in Detroit. Figure 9 adds 95\% confidence intervals from Fisher's z-transformation.

\begin{figure}[tbp]
\centering
\includegraphics[width=\linewidth]{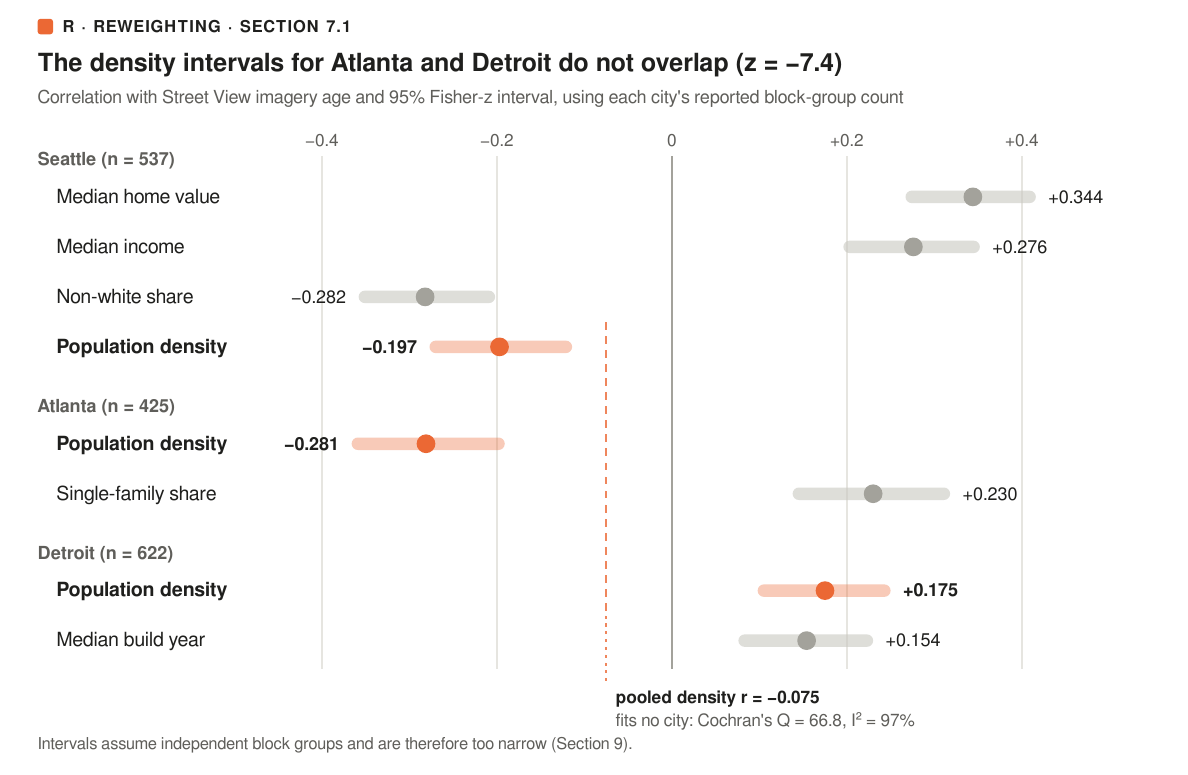}
\caption{Confidence intervals for the Street View correlations. Orange rows are population density; the dashed line is the pooled density correlation. Intervals assume independent block groups and are therefore too narrow. \emph{Source:} Correlations and n: Wang et al. (2025). Intervals and tests: authors' calculation (supplementary code).}
\label{fig:9}
\end{figure}

The density correlation in Atlanta differs from Detroit's (z = −7.38, p < 0.001), and Seattle's differs from Detroit's (z = −6.37, p < 0.001). Seattle and Atlanta do not differ (z = 1.37, p = 0.17). Across the three cities Cochran's Q is 66.8 on 2 degrees of freedom (p < 0.001), with I² = 97\%. A pooled correlation of −0.075 would describe none of the three cities. This is the empirical basis for the rule in Section 6 that selection models are fitted city by city.

Block groups within a city are spatially correlated, so the effective sample sizes are smaller than the counts used here and the intervals are too narrow. The sign change in Detroit is large enough that this is unlikely to reverse the conclusion.

\textbf{Look-ahead in text models.} The three standard models in Benhenda (2026) average −18.08 points of alpha decay and the three point-in-time models average +0.82, a difference of 18.90 points (Welch t = −9.69, p = 0.009). With three models per group an exact rank test cannot fall below p = 0.10, which it reaches. The six models share one agent framework and one pair of periods, so the test describes this benchmark, not language models in general.

\textbf{Change versus level.} Tempov keeps 80\% of its level R² when the target is decadal change in Malawi (0.69 against a level mean of 0.86) and 63\% in Mozambique (0.46 against 0.735). The source does not give the sample sizes needed to test these differences.

\subsection{Power for the time lock}

How much data would a test of H1 need? For a single predictor, the t-statistic of a predictive regression is approximately $\sqrt{T R^2/(1-R^2)}$, where T is the number of periods. A one-sided 5\% test with 80\% power then needs:

\begin{equation}
T^{*} = \left(z_{0.95} + z_{0.80}\right)^{2}\,\frac{1-\Delta R^{2}}{\Delta R^{2}} = (1.645 + 0.842)^{2}\,\frac{1-\Delta R^{2}}{\Delta R^{2}}
\end{equation}

Here ΔR² is the gap in predictive R² between a model trained past the forecast origin and a time-locked one.

We checked the approximation against a reported statistic. Hao and Wang (2023) report an in-sample R² of 1.28\% over January 2014 to December 2021, about 417 weekly observations. The formula implies t = 2.33; the paper reports t = −2.611 (absolute 2.61). The approximation understates the reported statistic by 11\%, so the sample sizes below are conservative but of the right order.

\begin{figure}[tbp]
\centering
\includegraphics[width=\linewidth]{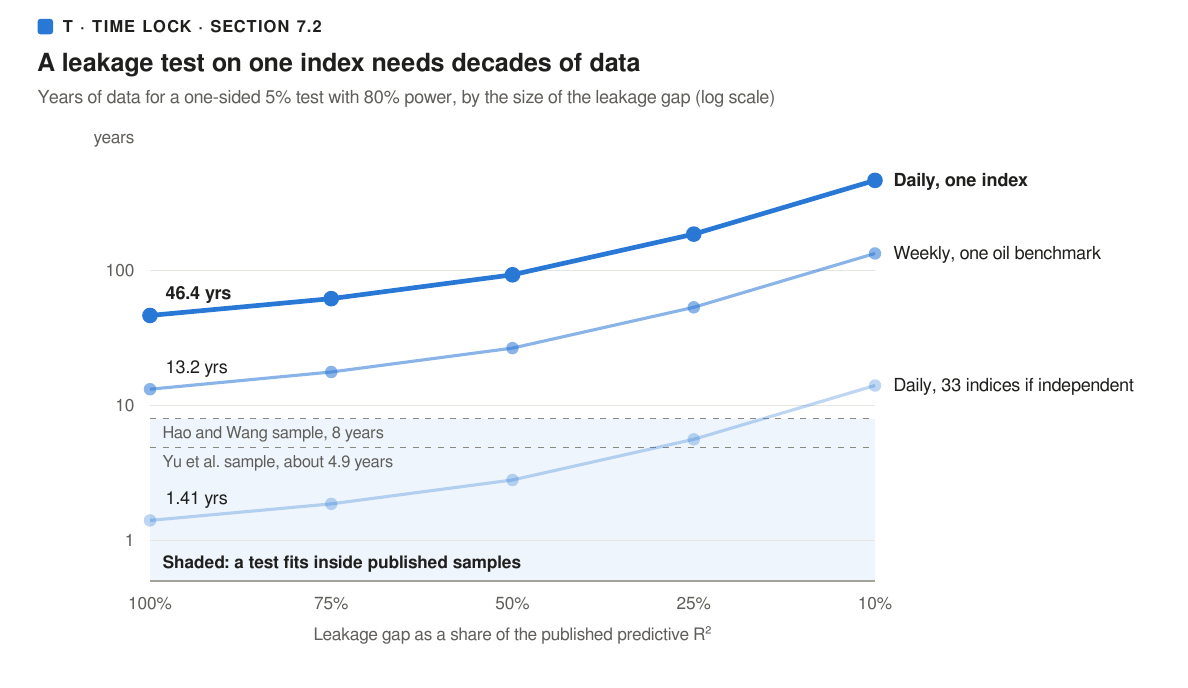}
\caption{Data needed to detect a leakage gap. The daily series uses the mean out-of-sample R² of 0.0529\% from Yu et al. (2023); the weekly series uses 0.89\% from Hao and Wang (2023). Dashed lines mark the length of each published sample, and the shaded band is what a test could cover within them. \emph{Source:} R² inputs: Yu et al. (2023), Hao and Wang (2023). Sample sizes: authors' calculation (supplementary code).}
\label{fig:10}
\end{figure}

The implication for design is direct. A gap as large as the whole published daily R² of Yu et al. (2023) needs about 46 years of data for one index. Even if their 33 indices were independent, which they are not, about 1.4 years of pooled data would be needed, and half that gap would need 2.8 years. A test on one oil benchmark or one retailer is unlikely to detect leakage of an economically relevant size. H1 must pool many assets, and its standard errors must allow for cross-sectional correlation.

\subsection{Calibrated simulation of reweighting (R) and anonymisation (A)}

\textbf{Design.} A city has 600 block groups, within the 425 to 622 reported by Wang et al. (2025). Income x₁ and density x₂ are standard normal with correlation −0.3, an assumption. The quantity of interest is the city mean of $y = 1 + 0.5x_1 + 0.3x_2 + 0.2x_1^2 + e$, with $e \sim N(0, 0.5^2)$, which gives y a standard deviation of 0.76.

A block group is observed by the wearable fleet with a probability that is logistic in income and density, plus route noise unrelated to y. The coefficients were chosen so that, across replications, the observation probability correlates −0.279 with income and +0.194 with density. These match the size of the Seattle coefficients in Figure 9, with the sign reversed because older imagery means less frequent observation. Mean coverage is 33\%.

The probability benchmark is a simple random sample of 80 block groups in which only income and density are observed. Each of the 2,000 replications draws a new city. We compare the naive mean of observed block groups, inverse-probability weighting with the Chen, Li and Wu (2020) propensity estimator, and the doubly robust estimator of Section 5.3. The ``wrong'' outcome model omits density and the squared income term; the ``wrong'' selection model omits density.

\begin{figure}[tbp]
\centering
\includegraphics[width=\linewidth]{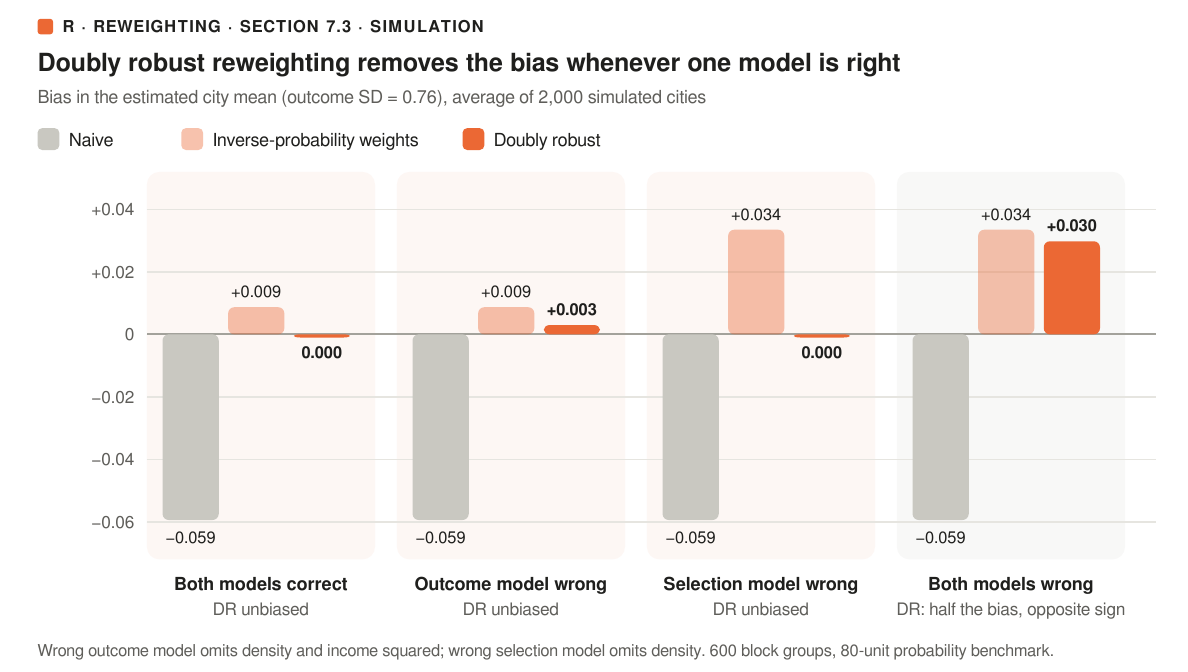}
\caption{Bias of three estimators of the city mean under four model specifications. Simulated data; coverage correlations calibrated to Wang et al. (2025). \emph{Source:} Simulation, authors' calculation (supplementary code) · 600 block groups, 80-unit probability benchmark.}
\label{fig:11}
\end{figure}

The naive mean is biased by −0.059, or 0.08 standard deviations, because the fleet over-samples dense, lower-income block groups. The doubly robust estimator is unbiased whenever either model is right. When both are wrong its bias is about half the naive bias in size and opposite in sign (+0.030 against −0.059). Its root mean squared error is only modestly lower than the naive mean's (0.069 against 0.073), because with 80 benchmark units sampling variance dominates. Variance falls as the fleet and benchmark grow; selection bias does not. The case for R is therefore strongest at scale.

\textbf{Anonymisation.} Each observed block group reports the mean of k wearer-day readings, with k = 1 + Poisson(19), an assumption of about 20 readings per covered block group per period. Readings are clipped to [0, 4], so one reading can move a cell total by at most Δ = 4. The released mean adds Laplace noise of scale $\Delta/(k\varepsilon)$. The doubly robust estimator is then applied to the released values.

\begin{figure}[tbp]
\centering
\includegraphics[width=\linewidth]{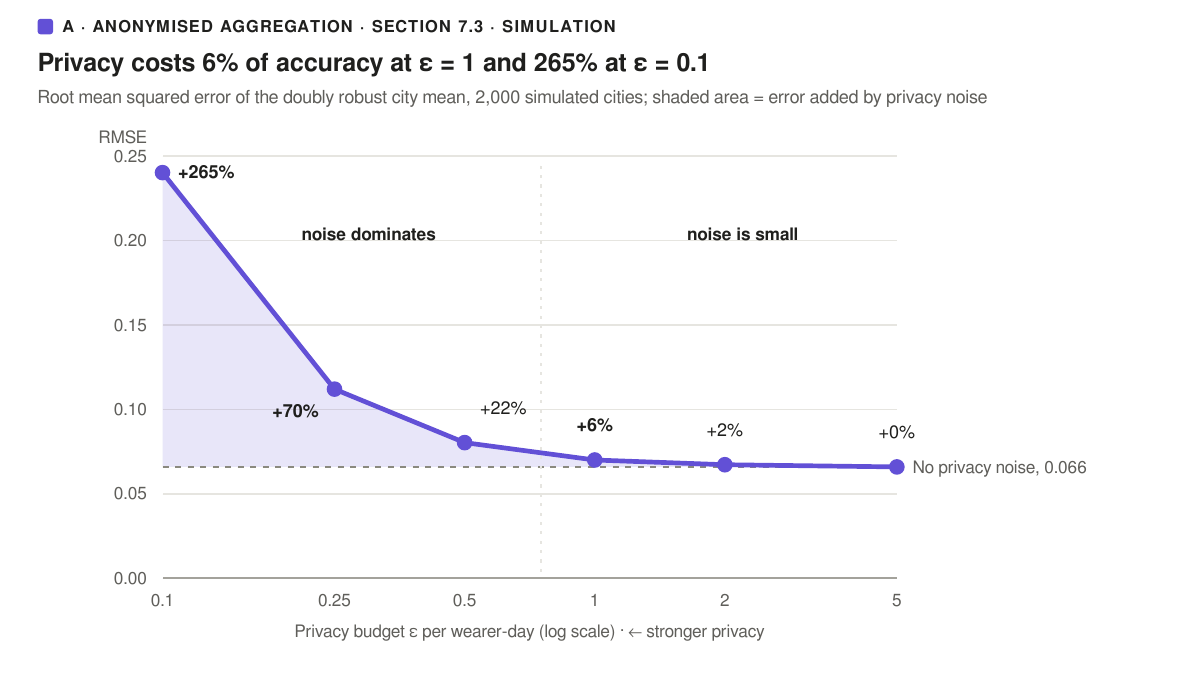}
\caption{Error of the doubly robust city mean as the privacy budget ε tightens. Simulated data; both models correctly specified. The shaded area is the error added by privacy noise. \emph{Source:} Simulation, authors' calculation (supplementary code) · Laplace noise of scale $\Delta/(k\varepsilon)$, Δ = 4, about 20 readings per block group.}
\label{fig:12}
\end{figure}

At ε = 1 anonymisation raises error by 6\% over the noise-free release. At ε = 0.25 the increase is 70\%, and at ε = 0.1 error is 3.6 times larger. Clipping adds a bias of about 0.009 at every budget. Because the noise scale is $\Delta/(k\varepsilon)$, halving the readings per cell has the same cost as halving ε. A real deployment must measure k before it can choose ε.

The simulation shows how the controls behave when coverage bias is of the published size. It does not show that glasses fleets have this bias. The correlations come from Street View imagery age, not from wearable coverage, and several parameters are assumed.

\section{Hypotheses and research design}

Table 4 states what EARTH would allow researchers to establish. None of these hypotheses has been tested. The sign of H1 is left open because the two published leakage studies disagree on it.

{\footnotesize\setlength{\tabcolsep}{4pt}
\begin{longtable}{>{\raggedright\arraybackslash}p{0.102\linewidth}>{\raggedright\arraybackslash}p{0.205\linewidth}>{\raggedright\arraybackslash}p{0.214\linewidth}>{\raggedright\arraybackslash}p{0.186\linewidth}>{\raggedright\arraybackslash}p{0.149\linewidth}}
\caption{Hypotheses, data and tests}\label{tab:4}\\
\toprule
\textbf{Hypothesis} & \textbf{Statement} & \textbf{Data} & \textbf{Test} & \textbf{Falsified if} \\
\midrule
\endhead
H1 Leakage & Signals from models with $v > \tau$ differ in measured out-of-sample performance from vintage-matched signals & Public Sentinel-2 imagery of the 48 ports in Yu et al. (2023); one architecture pretrained on archives truncated at successive years & $L(\tau)$ across origins; Clark–West and Diebold–Mariano tests & $L(\tau)$ is indistinguishable from zero at every origin \\
H2 Selection & Errors of uncorrected wearable or drone measurements correlate with neighbourhood covariates; reweighting (R) removes the correlation & A pilot device fleet in one city, matched to a probability benchmark (official price or footfall statistics) & Regress measurement error on x before and after calibration; confidence-interval coverage & No correlation before correction, or none removed after \\
H3 Decay & The predictive coefficient of a vision signal falls as access to it widens & Staggered vendor coverage, following the design of Katona et al. (2025) & Interaction of the signal with time since coverage or with subscriber counts & The coefficient is stable as access widens \\
H4 Privacy–utility & Private aggregates keep predictive power at budgets that give meaningful protection & Output of H2's fleet released at a grid of ε values & $R^2_{\mathrm{OS}}$ as a function of ε & Power is lost at every ε that gives meaningful protection \\
\bottomrule
\end{longtable}}

H1 tests the time lock (T) and can be run now with public data, because Sentinel-2 imagery is openly available and the container-count design of Yu et al. (2023) is documented. Its main cost is repeated pretraining, since each model vintage may see only data from before its date. Power is the main risk (Section 7.2, Figure 10). A leakage gap as large as the published daily R² would need about 46 years of data on one index, or about 1.4 years across 33 indices if they were independent; a gap half that size would need 2.8 years pooled. H1 must therefore be run on a panel of many assets, with standard errors that allow for correlation across assets on the same date. H2 to H4 need a device fleet and data agreements, so they are later-stage work.

\section{Critique and limitations}

We read the evidence, and this paper, as a referee would.

\begin{enumerate}
\item \textbf{The market-facing evidence is thin.} Four studies link imagery to asset prices. Two share an author (Hao), two appear in the same journal, and all use satellites. Retail and oil in the United States dominate. Null results with alternative data are rarely published, so the record probably overstates typical predictive power.
\item \textbf{Predictive power is small and costs are partly unmodelled.} Out-of-sample R² is 0.0529\% daily for container counts and about 0.89\% weekly for cloud cover. Hao and Wang (2023) do not model transaction costs in detail and note that one 25 km² high-resolution image can cost over US\$600. The 4.76\% spread in Katona et al. (2025) is net of stock loan fees but is earned only around announcements.
\item \textbf{Identification rests on assumptions that can fail.} Cloud cover may relate to weather that also moves energy demand. Hao and Wang report placebo tests, including no effect before satellite data existed and none for night-time clouds, which reduces but does not remove this concern. In Katona et al. (2025), vendors may choose which retailers to cover for reasons related to future news.
\item \textbf{Several key numbers come from preprints.} Zheng et al. (2026), Liu et al. (2025), Benhenda (2026) and Chen et al. (2026) were not peer reviewed when we read them. Benhenda's benchmark uses one author, one agent framework and two periods.
\item \textbf{H1 transfers an argument from text to vision.} Leakage in vision models is plausible but unmeasured, and its sign could be negative as Chen et al. (2026) found for time-series models.
\item \textbf{Selection evidence comes from professional imagery.} Figure 3 describes Street View cars, not glasses wearers. Their behaviour is undocumented, and H2 cannot be calibrated until it is measured.
\item \textbf{Section 7 tests published summaries, not raw data.} The Fisher intervals in Figure 9 treat block groups as independent. Neighbouring block groups are spatially correlated, so the intervals are too narrow, and the sign change in density should be rechecked on the block-group data. Benhenda's six models share prompts and test periods, so the Welch test (p = 0.009) treats them as more independent than they are; with three models per group, a Mann-Whitney test cannot fall below p = 0.10. The pooled power figure assumes the 33 indices are independent, and the power formula understates Hao and Wang's reported t-statistic by 11\%.
\item \textbf{The simulation shows mechanism, not magnitude.} Its coverage correlations are borrowed from Street View imagery age. The outcome model, the covariate correlation of −0.3, the 80-unit benchmark and the 20 readings per cell are our assumptions. If coverage depended on the outcome itself, for example if wearers avoided streets where shops are closing, no reweighting on covariates would remove the bias.
\item \textbf{Our search was not systematic.} We searched the web and arXiv and followed citations. We did not follow a pre-registered protocol such as PRISMA or score each study for risk of bias. For Mukherjee et al. (2021) we relied on the authors' institutional summary rather than the article. A journal submission should replace Section 3 with a registered systematic review.
\item \textbf{Privacy protection is incomplete.} Anonymised aggregation (A) bounds what can be learned about one wearer-day. It does not stop inference about neighbourhoods, which is the very quantity the signal measures. It also does not create consent for bystanders.
\item \textbf{The legal facts are US-centred and dated.} The FAA rule status is as of September 2026. European data-protection law, which we do not analyse, may be stricter for wearable cameras.
\end{enumerate}

\section{Conclusion}

Satellite imagery has produced a small set of credible, economically meaningful signals, together with clear evidence that unequal access to it transfers wealth to better-informed investors. Drones and AI glasses would widen the set of cameras. They would also enlarge three problems that the existing studies leave aside: models trained on later data, samples that follow their owners, and people recorded without consent.

EARTH treats each of these as a measurement problem with a known tool: edge extraction and anonymised aggregation under a stated privacy budget (E, A), reweighting against a probability sample (R) and a time lock on model vintage (T), with every release written to a hash-chained log (H). Section 7 shows what can be said before any fleet exists. The one published measure of coverage changes sign between cities, so R has to be fitted city by city. A test of T on a single index lacks power. In simulation, R removes a bias of 0.08 standard deviations and A at ε = 1 adds 6\% to error. The first hypothesis can be tested with public satellite data. Until it is, published backtests of vision-derived signals that use modern pretrained models cannot be assumed free of look-ahead bias.

\section*{Data and figure provenance}

No new primary data were collected. Every number in Tables 1 and 3 and in Figures 1 to 3, 7 and 8 is copied from the cited source. Apart from Section 7, our only arithmetic is the differences reported in Section 4.2, the 67\% combined regional share in Section 6, and the 2024 shipment figure in Figure 7, which is implied by Omdia's 2025 total and growth rate. Table 3 draws on company releases and analysts' press releases, which are not audited; where Omdia and Counterpoint differ we report both. Figures 4 to 6 are schematics of the framework; the dates in Figure 5 and the values and hashes in Figure 6 are illustrative, and the hashes are real SHA-256 digests of the entries shown. Figures 9 to 12 and every statistic in Section 7 are our calculations: Figures 9 and 10 from published estimates and sample sizes, Figures 11 and 12 from a simulation. The supplementary script analysis.py (Python with NumPy and SciPy, random seed 20261101) reproduces each of these numbers and writes them to results.json. Figure colours follow the step each figure bears on: E aqua, A violet, R orange, T blue, H magenta.

{\footnotesize\setlength{\tabcolsep}{4pt}
\begin{longtable}{>{\raggedright\arraybackslash}p{0.093\linewidth}>{\raggedright\arraybackslash}p{0.372\linewidth}>{\raggedright\arraybackslash}p{0.391\linewidth}}
\caption{Sources of the values in each figure}\label{tab:prov}\\
\toprule
\textbf{Figure} & \textbf{Values} & \textbf{Source and location} \\
\midrule
\endhead
Figure 1 & Alpha decay of six LLM trading agents, percentage points & Benhenda (2026), results table \\
Figure 2 & R² for asset wealth levels (Malawi 2008, 2018; Mozambique 2007, 2017) and decadal change & Zheng et al. (2026), results for census-based tests \\
Figure 3 & Pearson correlations between Street View imagery age and 2023 ACS block-group traits & Wang et al. (2025), city-level results; only coefficients reported in the text are plotted \\
Figure 4 & None (schematic) & Authors' design, Section 5 \\
Figure 5 & None (schematic of the time lock; dates illustrative) & Authors' design, Section 5.4 \\
Figure 6 & None (schematic of the hash-chained log; values illustrative, hashes are real SHA-256 digests) & Authors' design, Section 5.5 \\
Figure 7 & AI-glasses shipments 2025 and 2026 forecast; regional shares of smart-glasses shipments, H2 2025 & Omdia (2026); Counterpoint Research (2026a); 2024 implied from Omdia's growth rate \\
Figure 8 & Ground resolution and licence of five imagery sources & Umbra and Wyvern open-data catalogues; Satellite Evolution (2025); ESA (n.d.); USGS (n.d.) \\
Figure 9 & The Figure 3 correlations with 95\% Fisher z intervals; test of the density correlations across cities & Authors' calculation from Wang et al. (2025) coefficients and reported block-group counts (Seattle 537, Atlanta 425, Detroit 622); analysis.py, Part A1 \\
Figure 10 & Years of data needed to detect leakage at 80\% power & Authors' calculation from R² in Yu et al. (2023) and Hao and Wang (2023); formula checked against Hao and Wang's reported t; analysis.py, Part A4 \\
Figure 11 & Bias of naive, inverse-probability and doubly robust estimators & Authors' simulation, coverage correlations calibrated to Wang et al. (2025); analysis.py, Part B1 \\
Figure 12 & Root mean squared error against privacy budget ε & Authors' simulation; analysis.py, Part B2 \\
\bottomrule
\end{longtable}}

Figures are included as vector PDF; standalone SVG versions are supplied as ancillary files.

\section*{Use of AI tools}
The author used Claude (Anthropic), an AI assistant, to search the literature, draft and edit the text, write the analysis code and draw the figures. Every number was checked against its cited source, and the author takes full responsibility for the content.

\end{document}